# Inventory–Recovery-Aware Refueling Coordination of Fuel-Cell Heavy Goods Vehicles in Capacity-Constrained Hydrogen Corridors

Yiming Xu[1, †], Fulong Yao[2, †], Ruiyang He[1,*], Wentao Huang[3], Kecheng He[4], Maurizio Albano[1], and Liana Cipcigan[1]

***Abstract—***Hydrogen corridors for fuel-cell electric heavy goods vehicles will be deployed in stages, yet freight services cannot wait for a dense, high-capacity refueling network. This study formulates early corridor operation as an event-driven multi-agent decision problem that couples vehicle routing, driver-hours compliance, finite station inventory, time-varying hydrogen replenishment, refueling capacity, and queueing. We propose Hydrogen Inventory–Recovery Marginal-credit Heterogeneous-Agent Proximal Policy Optimization (HIRM-HAPPO), which lets trucks respond to earlier bookings and assigns each truck credit for the change its decision makes to projected station pressure. Across three hydrogen-supply conditions and five paired seeds, HIRM-HAPPO completed all 15 fleet tasks. Relative to HAPPO, the strongest standard learning baseline, it reduced mean fleet completion time by 37.8% and P95 cumulative queueing time by 69.5%, without increasing hydrogen refueling stops. Among the tested supply levels, HAPPO first matched the completion rate, fleet completion time, and queueing performance of HIRM-HAPPO at 250 kg $day^{-1}$ $station^{-1}$ when supplied with 1000 kg $day^{-1}$ $station^{-1}$. These results establish coordinated control as an operational bridge between pilot deployment and mature hydrogen infrastructure, allowing long-haul fuel-cell freight services to begin before corridor capacity is fully expanded.

## I. INTRODUCTION

DECARBONNIZING long-haul road freight requires vehicle technology and its energy infrastructure to develop as one operating system. Fuel-cell electric heavy goods vehicles (FCEV-HGVs) are a candidate for high-utilization, long-distance duty because compressed hydrogen can provide long driving range with short refueling stops [1], [2]. The UK Hydrogen Strategy identifies long-haul HGVs as a difficult-to-decarbonize segment with demanding range and refueling requirements, while the Zero Emission HGV and Infrastructure Demonstrator program is deploying vehicles and supporting infrastructure together to build evidence for commercial investment [3], [4]. Hydrogen refueling infrastructure nevertheless develops in stages. Station delivery involves site selection, engineering design, equipment procurement, construction, testing, and commissioning [5], and strategic studies distinguish an initial rollout from a mature network [6]. Freight services therefore need to operate while station coverage and capacity are still developing. Reliable operation before a complete corridor is available is a vehicle–infrastructure control problem.

Research in transportation electrification has established several components of this control problem. Highway charging schedulers select feasible stops and coordinate electric vehicles through estimates of future station conditions [7]. Multi-agent charging guidance has coupled traffic networks, charging stations, and driver decisions to provide real-time recommendations under congestion and future charging competition [8]. At the infrastructure level, hierarchical control has coordinated megawatt-scale truck chargers, stationary storage, and distributed energy resources across supervisory and real-time timescales [9], while distributed methods have coordinated multiple fast-charging stations under uncertain demand [10]. For a battery-electric truck fleet, Bertucci et al. jointly optimized charger deployment and truck charging schedules, reducing total installed charging power and shortening queues [11]. A hydrogen corridor adds a physical inventory state that can be depleted, replenished over time, and constrained by storage-bank recovery after successive H35 fills [12]. Queue forecasts and dispenser availability alone therefore do not establish whether promised hydrogen will remain available for vehicles arriving later.

Hydrogen research addresses complementary parts of the system. A generic framework for the analysis and design of a strategic hydrogen refueling infrastructure, called ATHENA, combines freight-demand analysis, hydrogen refueling station location and capacity optimization, supply and delivery design, and agent-based operational simulation for heavy goods vehicles [6]. Station-process models resolve 35-MPa refueling, cascade storage, compressor replenishment, and the relation between buffer storage and daily fueling capacity [12]. Distributed hydrogen-station studies use multi-agent reinforcement learning (MARL) to schedule electrolyzers, storage, renewable generation, and grid services against time-varying hydrogen demand [13], [14]. Integrated electric–hydrogen–transport formulations have further coupled real-time vehicle charging and hydrogen-refueling schedules with downstream battery, hydrogen-storage, and renewable-energy dispatch [15]. Long-haul electric-truck models have also integrated charging-location decisions, routing, and statutory driver working hours [16]. More recently, fleet-level learning approaches have represented the prospective consequences of charging actions and their interactions through shared charging resources, allowing vehicles to coordinate routing, charging, and rest decisions under infrastructure competition [17]. Collectively, these studies address three key aspects of hydrogen corridor operation: infrastructure planning, station energy management, and vehicle routing and scheduling.

[1]Yiming Xu, Maurizio Albano, Ruiyang He and Liana Cipcigan are with the School of Engineering, Cardiff University, Queen's Buildings, The Parade, Cardiff CF24 3AA, United Kingdom (e-mail: XuY130@cardiff.ac.uk; AlbanoM@cardiff.ac.uk; CipciganLM@cardiff.ac.uk; HeR8@cardiff.ac.uk).

[2]Fulong Yao is with the Department of Computer Science and Informatics, School of Computational and Mathematical Sciences, Cardiff University, Abacws, Senghennydd Road, Cardiff CF24 4AG, United Kingdom (e-mail: YaoF@cardiff.ac.uk).

[3]Wentao Huang is with the Department of Electrical Engineering, Shanghai Jiao Tong University, Shanghai 200240, China (e-mail: hwt8989@sjtu.edu.cn).

[4]Kecheng He is with the School of New Energy and Power Engineering, Lanzhou Jiaotong University, Lanzhou 730070, China (e-mail: kchhe@mail.lzjtu.cn).

[†]Yiming Xu and Fulong Yao contributed equally to this work.

*Corresponding author: Ruiyang He (e-mail: HeR8@cardiff.ac.uk).

The remaining gap becomes most visible during early corridor operation, when several trucks may commit to the same hydrogen station before its inventory has recovered. Suppose one truck books a refueling stop while the station still appears adequately supplied. A later truck making its decision may observe a free or soon-to-be-free H35 bay, yet the earlier commitment may have already consumed the hydrogen that would otherwise have been available at its arrival time. Hydrogen inventories take time to recover after refueling [12]. Suppose two trucks independently select the same station. The first truck may consume most of the available hydrogen before the second arrives. Even if the dispenser is free, the second truck must wait until the station has replenished enough hydrogen to complete its refueling. This creates two coupled coordination problems. First, when a truck chooses a station, its policy must account for refueling commitments already made by other vehicles, rather than only the station’s current physical state [6]. Second, when the resulting inventory pressure and queueing appear hours later, training must relate those consequences to the earlier vehicle decisions that created them. Existing work addresses important parts of this problem through infrastructure planning hydrogen-station operation [12]–[14], integrated transport–energy scheduling [15], and shared-resource vehicle coordination [17], but does not establish this decision-to-recovery link for long-haul FCEV-HGV fleet operation. The operational question is therefore whether coordinating present refueling commitments around future inventory recovery can sustain reliable freight service before the corridor reaches mature hydrogen capacity.

This paper formulates that problem as an event-driven, partially observable multi-agent decision process and proposes Hydrogen Inventory–Recovery Marginal-credit Heterogeneous-Agent Proximal Policy Optimization (HIRM-HAPPO), built on the sequential policy-update structure of HAPPO [18]. The contributions are as follows.

1) An inventory-aware fleet-control formulation that decouples hydrogen availability from dispenser capacity is developed. Unlike standard queueing-based refueling models, it embeds mass-conserving inventory depletion, station recovery, and driver-hours rules directly into vehicle decisions. It reframes delayed fuel scarcity as a coordination state within a unified test bed for rule-based, optimization, and learning-based policies.

2) A decision-to-recovery coordination mechanism is proposed to link vehicle commitments to both subsequent decisions and learning credit. During execution, sequential $H_2$ reservation propagates each refueling commitment forward so that later vehicles condition their choices on earlier bookings. During training, marginal $H_2$ credit propagates the resulting station pressure backward to the vehicle decision that created it, while a dual-head critic separates fleet-level performance from vehicle-specific coordination return.

3) An infrastructure–control perspective for staged hydrogen-corridor deployment. Evaluated across phased station layouts, fleet loads, and constrained supply windows, HIRM-HAPPO sustains full fleet operability and substantially reduces completion time and severe queueing without increasing refueling stops. Under tight early-stage hydrogen supply, it matches the operational reliability and service quality that standard RL achieves only at much higher station supply levels, establishing coordinated fleet control as an operational bridge from pilot corridors to mature refueling networks.

## II. EVENT-DRIVEN CORRIDOR MODEL AND COORDINATION PROBLEM

### *A. Corridor Operation and Information Structure*

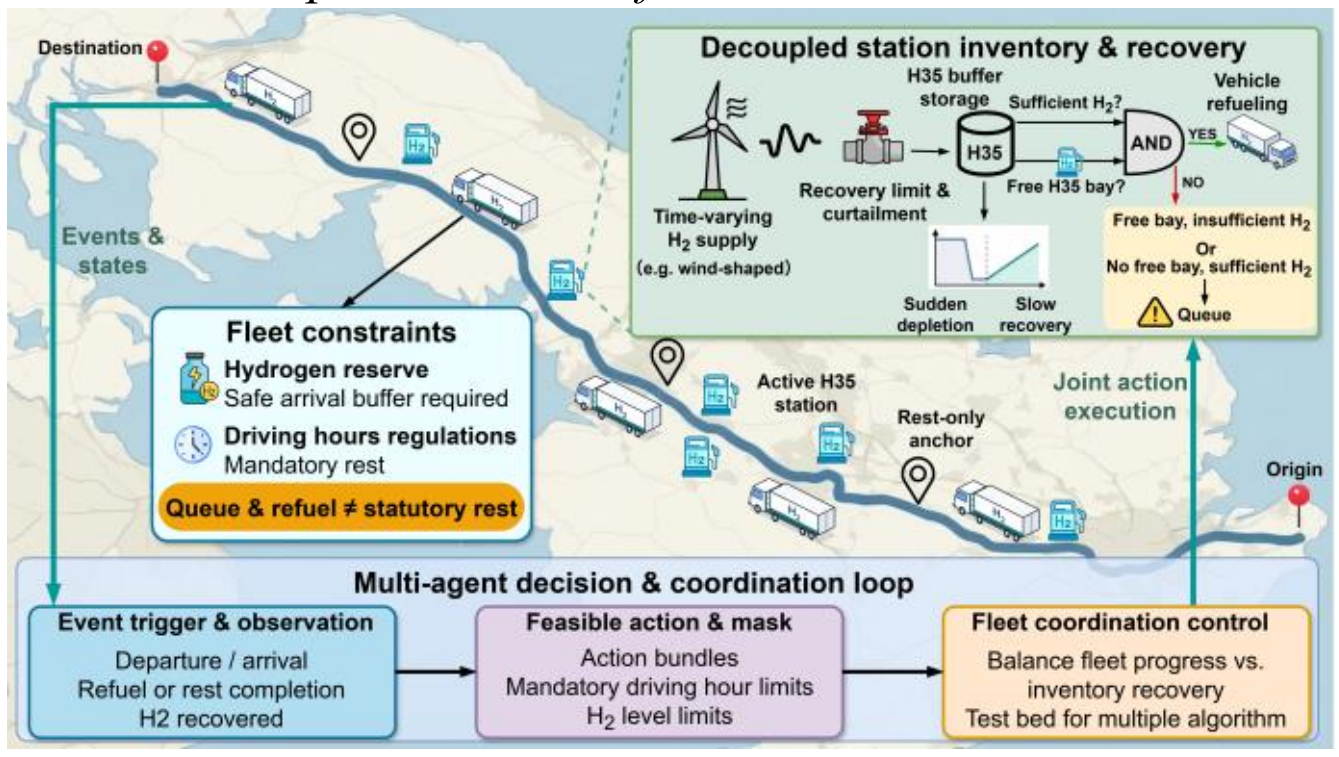

Fig. 1. Overview of the event-driven hydrogen freight corridor model.

Fig. 1 gives an overview of the corridor system model. It couples vehicle hydrogen and driver-hours constraints (Section II-B) with station inventory recovery and bay availability (Section II-C). At each event, feasible actions are filtered before entering the fleet controller, forming a common test bed for different policies (Sections II-D and II-E).

A directed freight corridor is represented by an ordered set of service anchors $\mathcal{V} = \{0,1,\ldots,M+1\}$, where anchors $0$ and $M+1$ denote the origin and destination. A subset $\mathcal{S} \subseteq \mathcal{V}$ provides H35 refueling service, while the remaining anchors may provide rest facilities only. A fleet $\mathcal{N} = \{1,\ldots,N\}$ travels in the same corridor direction. Each vehicle has an individual departure time and must reach the destination while satisfying hydrogen, station-capacity, and driver-hours constraints.

The system evolves at event times $t_k$, including vehicle departure, anchor arrival, completion of refueling or rest, and station reopening after sufficient hydrogen recovery. Vehicles requiring decisions at the same event time form the active set $\mathcal{D}_k$. After their actions are selected, the simulator advances directly to the next event. This event-driven formulation avoids artificial decisions during uninterrupted driving or service.

The global state $x_k$ contains the current vehicle states, station states, and corridor time. The vehicle state records its route position, remaining hydrogen, driving-hour counters, current operating mode, and completed services. The station state records its usable H35 inventory, hydrogen supply rate, active service bays, queue, and existing service commitments. Each vehicle observes its own state and a fixed candidate table describing reachable anchors ahead. The centralized critic may access the current fleet and station state during training, while policy execution relies only on the information available to the vehicle at the decision time.

## *B. FCEV-HGV and Driver-Hours Dynamics*

Let $d_{ij}$ denote the road distance from anchor $i$ to anchor $j$, $v_n$ the operating speed of vehicle $n$, and $\eta_n$ its hydrogen consumption per unit distance. The travel time and hydrogen state after a movement are

$$\Delta t_{n,ij} = \frac{d_{ij}}{v_n}, {h_n}^+ = h_n - \eta_n d_{ij} \tag{1}$$

subject to

$${h_n}^+ \geq h_n^{\mathrm{res}} \tag{2}$$

where $h_n^{\mathrm{res}}$ is the minimum hydrogen reserve. The reserve constraint is enforced before departure, so an action that cannot reach its target safely is removed from the legal action set.

Each vehicle also carries a continuous-driving counter $c_n$ and a daily-driving counter $d_n^{\mathrm{drv}}$. Driving for $\Delta t$ updates these counters as

$$\left({c_n}^+, {d_n^{\mathrm{drv}}}^+\right) = \begin{cases} (c_n + \Delta t, d_n^{\mathrm{drv}} + \Delta t) & \text{drive} \\ (0, d_n^{\mathrm{drv}}) & \text{break} \\ (0,0) & \text{daily rest} \end{cases} \tag{3}$$

A movement is legal only when ${c_n}^+ \leq \bar{c}$ and ${d_n^{\mathrm{drv}}}^+ \leq \bar{d}$. The numerical limits and qualifying rest durations follow the applicable goods-vehicle driver-hours rules [19]. Queueing, refueling, and service preparation do not count as statutory rest. Consequently, the policy must decide explicitly when a driver takes a qualifying break or daily rest.

## *C. Hydrogen Station Inventory and Recovery*

Each active station $s \in \mathcal{S}$ has usable H35 inventory $I_s(t)$, storage limit $\overline{I_s}$, recovery limit $\rho_s$, and exogenous time-varying hydrogen supply $u_s(t)$. Between two consecutive station events $t$ and $t'$, the accepted hydrogen inflow is

$$Q_s^{\mathrm{in}}(t,t') = \min\left\{\int_t^{t'} u_s(\tau)\, d\tau, \rho_s(t'-t), \overline{I_s} - I_s(t)\right\} \tag{4}$$

The three terms represent available external supply, the station recovery limit, and free storage capacity. The station inventory then follows the mass balance:

$$\begin{gathered} I_s(t') = I_s(t) + Q_s^{\mathrm{in}}(t,t') - Q_s^{\mathrm{out}}(t,t'); \\ 0 \leq I_s(t') \leq \overline{I_s} \end{gathered} \tag{5}$$

This formulation separates hydrogen availability from refueling-bay availability and preserves mass conservation throughout the episode. It also captures supply curtailment when the storage buffer is full [12].

A vehicle arriving with $h_n^{\mathrm{arr}}$ requests the amount required to restore its tank capacity $\overline{h_n}$. Its requested mass and service duration are

$$q_{ns} = \overline{h_n} - h_n^{\mathrm{arr}}, T_s^{\mathrm{ref}}(q_{ns}) = T_s^0 + \frac{q_{ns}}{f_s} \tag{6}$$

where $T_s^0$ is the fixed service overhead and $f_s$ is the H35 delivery rate.

Let $e_{\mathrm{ns}}$ be the time truck $n$ enters the first-come, first-served queue at station $s$. A truck that takes a break before refueling enters the queue when its break ends. Let $\mathcal{T}_{\mathrm{ns}}$ contain the station events at which this request is first in line and a bay is free. For a served request, the start time and actual waiting time are

$$\begin{gathered} t_{\mathrm{ns}}^{\mathrm{start}} = \min\{u \in \mathcal{T}_{\mathrm{ns}} : I_s(u^-) \geq q_{\mathrm{ns}}\} \\ W_{\mathrm{ns}} = t_{\mathrm{ns}}^{\mathrm{start}} - e_{\mathrm{ns}} \end{gathered} \tag{7}$$

Here $I_s(u^-)$ is the inventory available immediately before this admission, after any earlier admissions at the same time. The station deducts the requested mass when service starts. A booking leaves physical inventory unchanged. Summing $W_{\mathrm{ns}}$ over a truck’s refueling stops gives its cumulative queueing time.

## *D. Action Bundles and Feasibility*

At event $k$, vehicle $n$ selects an action bundle

$$a_{n,k} = (j,m), j \in \mathcal{V}, m \in \mathcal{M} \tag{8}$$

where $j$ is the target anchor and $m$ specifies the service sequence. The service modes are pass, refuel, qualifying break, refuel followed by break, break followed by refuel, daily rest, and continue to destination. Refuel-then-break and break-then-refuel remain separate actions because they create different queueing, bay-occupation, and driver-hours outcomes.

A shared action-preview function evaluates every candidate bundle before policy selection. For each candidate, it estimates arrival time, arrival hydrogen, requested hydrogen, service eligibility, expected completion time, resulting driver-hours state, and onward reachability. These checks define the joint feasibility indicator $F_n(a|x_k)$. The preview then produces a legal-action mask $M_{n,k}$ and a candidate-consequence vector $C_{n,k}(a)$:

$$M_{n,k}(a) = \mathbf{1}\{F_n(a|x_k)\} \tag{9}$$

Actions targeting passed anchors, violating the hydrogen reserve, exceeding driving limits, requesting unavailable services, repeating completed services, or leaving no feasible onward movement are masked. Queueing and temporary resource pressure do not make an action illegal. They remain operational consequences that the policy must coordinate. The same action bundles, preview logic, and hard constraints are used by all policies evaluated by event replay.

## *E. Event-Driven POMG and Objective*

The corridor is formulated as an event-driven partially observable Markov game

$$\mathcal{G} = \langle \mathcal{N}, \mathcal{X}, \{\mathcal{A}_n\}, \{\mathcal{O}_n\}, P, r, \gamma \rangle \tag{10}$$

where $\mathcal{X}$ is the global state space, $\mathcal{A}_n$ and $\mathcal{O}_n$ are the action and observation spaces of vehicle $n$, $P$ is the event-driven transition function, $r$ is the shared reward, and $\gamma$ is the discount factor.

The reward combines fleet-level progress and task completion with action-level coordination:

$$r_k = \lambda_{\text{team}} r_k^{\text{team}} + \frac{\lambda_{\text{coord}}}{N} \sum_{n \in \mathcal{D}_k} r_{n,k}^{\text{coord}} \tag{11}$$

The team reward accounts for fleet progress, elapsed time and the terminal outcome. Only vehicles acting at the current event contribute a coordination reward. The sum is divided by the total fleet size $N$, so inactive vehicles contribute zero. Section III defines the individual coordination reward.

The control objective is

$$\max_{\pi} \mathrm{E}_{\pi} \left[ \sum\nolimits_{k=0}^{K} \gamma^k r_k \right] \tag{12}$$

subject to hydrogen reachability, inventory conservation, H35 service capacity, driver-hours compliance, and corridor-order constraints. A fleet task is counted as successful only when every vehicle reaches the destination without physical, station-capacity, or driver-hours violations.

## III. HIRM-HAPPO

### *A. Integrated HIRM-HAPPO Architecture*

HIRM-HAPPO retains the sequential policy updates of HAPPO [18]. It uses the same booking in two ways. At dispatch, a booking changes the station information available to the next truck. During training, its effect on projected station pressure contributes to the reward of the truck that made it.

Fig. 2 shows the decision and training loops. The shared action preview supplies the legal action mask and the expected consequences of each candidate. The actors build a joint action one truck at a time. During training, separate value heads estimate fleet and vehicle coordination returns.

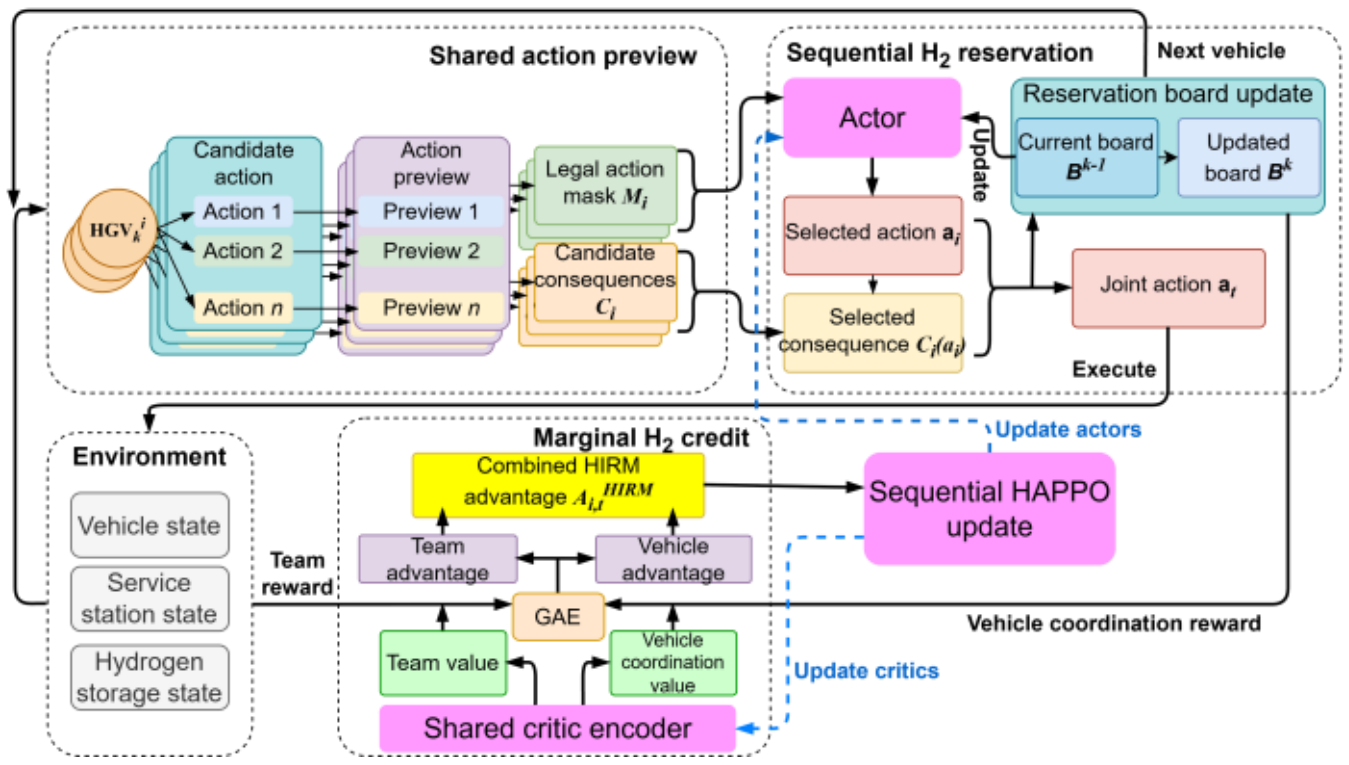

Fig. 2. HIRM-HAPPO framework.

### *B. Reservation-Conditioned Sequential Actor*

Let $\mathcal{D}_t$ denote the trucks acting at event $t$. Equation (13) gives their decision order.

$$\sigma_t = \left(i_1, \ldots, i_{D_t}\right), D_t = |\mathcal{D}_t| \tag{13}$$

The initial board ${B_t}^0$ starts from the current station state and outstanding bookings. A refueling booking records the station, expected service arrival time and requested hydrogen mass. After vehicle $i_k$ selects $a_{i_k,t}$, its selected consequence updates the board as

$${B_t}^k = F_B \left( {B_t}^{k-1}, a_{i_k,t}, C_{i_k,t}\left(a_{i_k,t}\right) \right) \tag{14}$$

A booking leaves physical inventory unchanged until refueling starts. At its turn, each truck observes its own state and current station features, including inventory, supply rate, queue length, free bays and outstanding bookings per station divided by fleet size. Let $\tilde{o}_{i_k,t}$ denote this observation after the preceding choices. The legal action mask checks reachability and service and driving constraints. Several trucks may still select the same station.

$$\pi(a_t | x_t, \sigma_t) = \prod_{k=1}^{D_t} \pi_{i_k} \left( a_{i_k,t} | \tilde{o}_{i_k,t}, M_{i_k,t} \right) \tag{15}$$

Equation (15) conditions the joint policy on the order in (13). Each active truck acts once. Later trucks can respond to bookings made earlier in that event, and the environment executes the resulting joint action. The decision order is sampled anew at each event with multiple active trucks.

### *C. Dual-Head Critic and Marginal $H_2$ Credit*

During training, the simulator scores each booking against the station's outstanding commitments. The pressure function combines three terms.

$$P(B) = w_I P_I(B) + w_Q P_Q(B) + w_R P_R(B) \tag{16}$$

For each station $s$, order requests due within the next $H$ hours by expected service arrival $\tau_{\text{sj}}$, breaking ties by vehicle ID. Request $j$ calls for $q_{\text{sj}}$ kg. From the last inventory update $l_s$ to time $x$, supply and recovery limit the inflow $G_s(x)$. The buffer capacity limits projected availability $A_s(x)$ as in (4).

$$\begin{gathered} G_s(x) = \min \left\{ \int_{\ell_s}^{x} u_s(\xi)\, \mathrm{d}\xi, \rho_s(x - \ell_s) \right\} \\ A_s(x) = \min\{\overline{I_s}, I_s(\ell_s) + G_s(x)\} \end{gathered} \tag{17}$$

At each arrival, inventory pressure counts the positive difference between cumulative booked mass $D_{\text{sj}}$ and projected availability. With time-discount factor $0 < \beta \leq 1$, fleet size $N$, and common tank capacity $\bar{h}$, this gives

$$\begin{gathered} \omega_{sj} = \beta^{\frac{\tau_{sj} - t}{H}}, D_{sj} = \sum\nolimits_{l=1}^{j} q_{sl} \\ P_I(B) = \frac{1}{N\bar{h}} \sum\nolimits_{s} \sum\nolimits_{j} \omega_{sj} \left[ D_{sj} - A_s(\tau_{sj}) \right]_+ \end{gathered} \tag{18}$$

Here $[z]_+ = \max(0, z)$. For example, two bookings of 18 and 20 kg against 30 kg available at the second arrival give an 8 kg shortfall before weighting. During training, the simulator uses the historical supply profile to project recovery. At dispatch, the actor observes current supply and booking counts. The bay-overlap and recovery-load terms are defined in supplementary equations (S1) and (S2).

The marginal hydrogen credit of vehicle $i_k$ equals the pressure before its choice minus the pressure after it. The vehicle coordination reward also deducts the estimated duration of the selected action, normalized by the episode time limit and weighted as follows.

$$\begin{gathered} m_{i_k,t}^{\mathrm{H_2}} = P\left({B_t}^{k-1}\right) - P\left({B_t}^{k}\right) \\ r_{i_k,t}^{\text{coord}} = m_{i_k,t}^{\mathrm{H_2}} - w_T \Delta \bar{t}_{i_k,t} \end{gathered} \tag{19}$$

A booking that increases pressure receives negative marginal credit. Summing the marginal credits over the event gives the initial pressure minus the final pressure. The action-duration penalty is applied separately to each truck.

**Algorithm 1:** HIRM-HAPPO

**Input:** Corridor simulator, actors $\{\pi_{\theta_i}\}$, dual-head critic $V_\phi$, training budget.

**Output:** Trained policies for event-driven fleet control.

- **while** training budget remains **do**
  - Clear rollout buffer $R$.
  - **for** each decision event $t$ in the rollout **do**
    - $B_t^0 \leftarrow$ current station state and outstanding bookings.
    - $\sigma_t = (i_1, \ldots, i_{D_t}) \leftarrow \mathrm{Permute}(D_t)$.
    - **for** $k = 1, \ldots, D_t$ **do**
      - $i \leftarrow i_k$; $o_{i,t} \leftarrow \mathrm{Observe}_i(x_t, B_t^{k-1})$ using per-station booking counts $/N$.
      - $(M_{i,t}, C_{i,t}) \leftarrow \mathrm{Preview}_i(x_t)$ using the feasibility checks in (9).
      - $a_{i,t} \sim \pi_{\theta_i}(\cdot \mid o_{i,t}, M_{i,t})$; store its log probability.
      - $B_t^k \leftarrow B_t^{k-1}$.
      - **if** $a_{i,t}$ includes refueling **then**
        - $B_t^k \leftarrow F_B(B_t^{k-1}, a_{i,t}, C_{i,t}(a_{i,t}))$.
      - $m_{i,t}^{H_2} \leftarrow P(B_t^{k-1}) - P(B_t^k)$, using (16)–(18).
      - $r_{i,t}^{\mathrm{coord}} \leftarrow m_{i,t}^{H_2} - w_T \, \Delta \bar{t}_{i,t}$.
    - Execute joint action $a_t$; observe $r_t^{\mathrm{team}}$ and the next event.
    - Store transition, active trucks, actor inputs, log probabilities and rewards in $R$.
  - $(A^{\mathrm{team}}, \hat{R}^{\mathrm{team}}) \leftarrow \mathrm{GAE}(r^{\mathrm{team}}, V_\phi^{\mathrm{team}})$.
  - $(A_i^{\mathrm{coord}}, \hat{R}_i^{\mathrm{coord}}) \leftarrow \mathrm{GAE}(r_i^{\mathrm{coord}}, V_{\phi,i}^{\mathrm{coord}})$ for each truck $i$.
  - $\tilde{A}_{i,t} \leftarrow \mathrm{Normalize}_{\mathrm{active}}(\lambda_{\mathrm{team}} A_t^{\mathrm{team}} + \lambda_{\mathrm{coord}} A_{i,t}^{\mathrm{coord}})$.
  - $F_{0,t} \leftarrow 1$; draw an independent actor update order $(j_1, \ldots, j_N)$.
  - **for** $\ell = 1, \ldots, N$ **do**
    - Update $\theta_{j_\ell}$ on its active samples by (21), using $F_{\ell-1,t} \, \tilde{A}_{j_\ell,t}$.
    - $F_{\ell,t} \leftarrow F_{\ell-1,t} \, \rho_{j_\ell,t}^{\mathrm{updated}}$ on active samples; carry $F_{\ell-1,t}$ forward otherwise.
  - Fit both critic heads to $\hat{R}^{\mathrm{team}}$ and $\hat{R}_i^{\mathrm{coord}}$; use active trucks for the vehicle loss.
- **return** trained actors $\{\pi_{\theta_i}\}_{i=1}^N$.

The shared critic encoder maps the pre-event fleet and station state to $z_t$. The team head uses this shared state. The vehicle head also uses the observation available to that truck at its turn. Generalized advantage estimation (GAE) combines each reward trajectory with its corresponding value estimates. The two advantages then enter the actor update with their respective weights.

$$
\begin{gathered}
V_t^{\mathrm{team}} = f_{\mathrm{team}}(z_t), V_{i,t}^{\mathrm{coord}} = f_{\mathrm{coord}}(z_t, \tilde{o}_{i,t}) \\
A_t^{\mathrm{team}} = \mathrm{GAE}_t(r^{\mathrm{team}}, V^{\mathrm{team}}) \\
A_{i,t}^{\mathrm{coord}} = \mathrm{GAE}_t(r_i^{\mathrm{coord}}, V_i^{\mathrm{coord}}) \\
A_{i,t}^{\mathrm{HIRM}} = \lambda_{\mathrm{team}} A_t^{\mathrm{team}} + \lambda_{\mathrm{coord}} A_{i,t}^{\mathrm{coord}}
\end{gathered}
\tag{20}
$$

All learning methods use the same reward components and weights. The standard methods train on the shared scalar reward in (11). HIRM-HAPPO keeps the common team reward and pairs it with each truck’s own coordination reward. Its actor therefore receives a vehicle-specific advantage.

### *D. HIRM Advantage and Sequential Policy Update*

Training uses generalized advantage estimation [20] and the clipped PPO objective [21] within the sequential HAPPO update [18]. The order of policy updates is sampled independently of the within-event decision order. For the actor $j_\ell$ updated in position $\ell$, let $\rho_{j_\ell,t}$ be its updated-to-behavior policy probability ratio and $\overline{\rho_{j_\ell,t}}$ its value clipped to $[1 - \varepsilon, 1 + \varepsilon]$. The product of earlier actors’ update ratios for this sample, $F_{\ell-1,t}$, multiplies the HIRM advantage standardized over active samples, $\hat{A}_{j_\ell,t}^{\mathrm{HIRM}}$. With $\tilde{A}_{j_\ell,t} = F_{\ell-1,t} \hat{A}_{j_\ell,t}^{\mathrm{HIRM}}$, the clipped policy surrogate is

$$
L_{j_\ell} = \mathrm{E}\left[\min\left(\rho_{j_\ell,t} \tilde{A}_{j_\ell,t}, \overline{\rho_{j_\ell,t}} \tilde{A}_{j_\ell,t}\right)\right] \tag{21}
$$

Each actor update uses its active samples and includes an entropy bonus. The shared encoder and value heads are then fitted to the team and vehicle returns. Algorithm 1 distinguishes the order in which trucks choose stops at each event from the independently sampled order of actor updates during training.

### *E. Complexity and Event-Driven Online Execution*

For $D_t$ active vehicles and $A$ encoded action bundles, the number of candidate scores is $O(D_t A)$. The implementation also rebuilds station observations and legal masks as trucks act. The frozen actors select actions without evaluating the critic.

At deployment the actors use the current observations, legal masks and same-event booking updates. Pressure-based training rewards and critic values are outside the action-selection path. Section V-E reports the measured joint-decision latency.

## IV. CASE STUDY AND EVALUATION DESIGN

### *A. Prospective Folkestone–Glasgow Hydrogen Corridor*

The case study considers a 794-km northbound freight movement from Folkestone to Glasgow. Folkestone hosts the UK terminal of the Channel Tunnel freight service and connects cross-Channel HGV traffic directly to the strategic road network [22]. The corridor therefore provides a demanding long-haul setting in which hydrogen availability, station queues, and statutory rest interact across several operating days. The route is prospective: none of its 17 candidate nodes is treated as an operating public HGV hydrogen station. Each node is a road-verified motorway service area or truck stop with HGV access and rest facilities. A node without activated hydrogen service remains available for a legal rest but cannot refuel a vehicle. Route detail, road evidence, and present hydrogen-station status are reported in Supplementary Table S1. Fig. 3 maps the corridor.

### *B. Phased Infrastructure Scenarios*

The layouts in Fig. 3 were fixed before evaluation (Supplementary Table S2). K5 opens five stations, K8 adds three, and K10 adds two.

Site selection follows an auditable corridor design rule. A candidate must first provide verified HGV access and rest. Feasible northbound connections must then satisfy the smaller of the vehicle-range limit and the distance reachable within 4.5 h of continuous driving, which gives an effective limit of 369 km. Within that limit, the design first preserves a feasible origin–destination path, then minimizes the required refueling count to remove mandatory single-site bottlenecks.

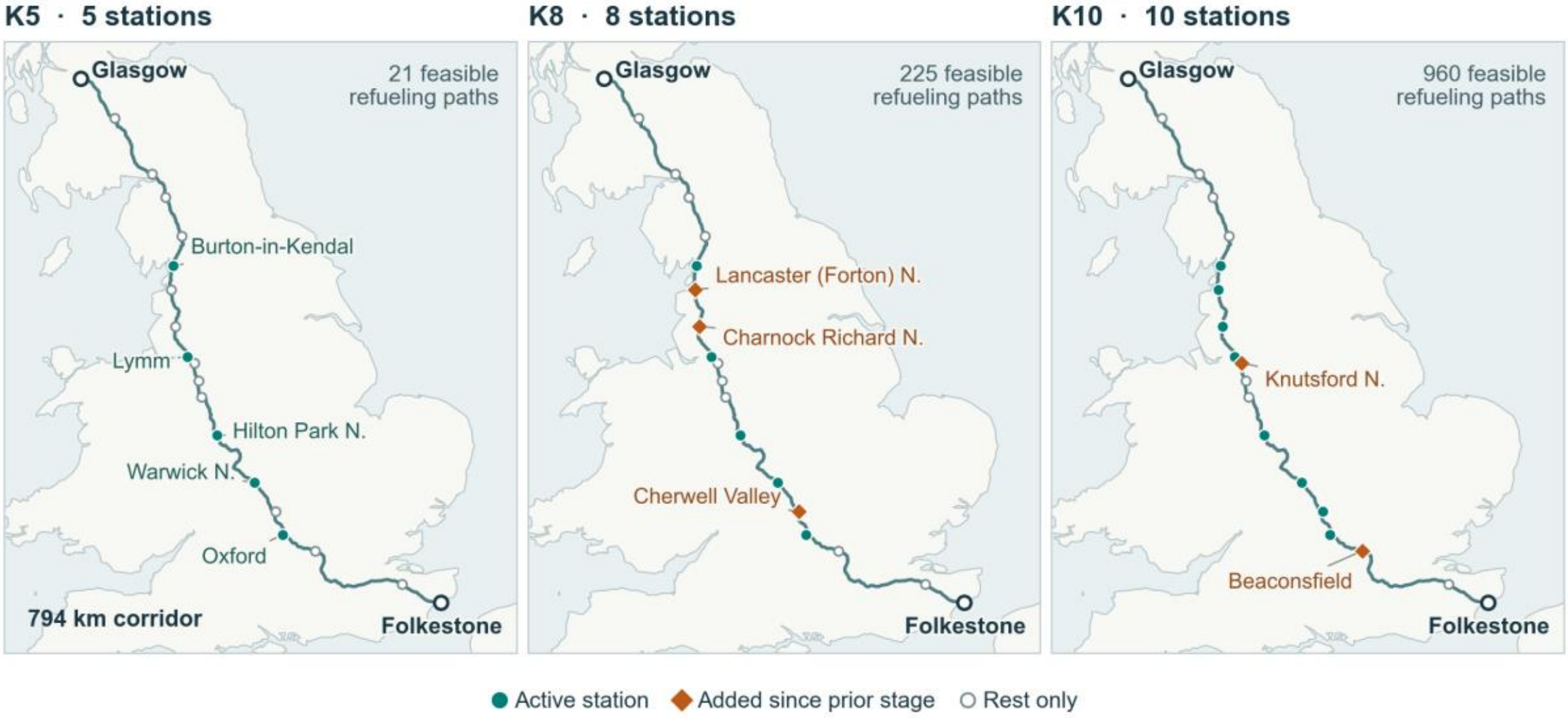

Fig. 3. Phased hydrogen-station deployment on the Folkestone–Glasgow corridor. Map data: Natural Earth and © OpenStreetMap contributors (openstreetmap.org/copyright).

TABLE I. Core case study and evaluation parameters

| Category | Parameter | Main value | Basis |
| --- | --- | --- | --- |
| Corridor | Route and task | 794 km, northbound | Audited road route |
| Experiment | Main fleet and active stations | $N = 30$; $K = 10$ | Main training case |
| Vehicle | Usable $H_2$ storage | 31.08 kg at 350 bar | Hyundai XCIENT [23] |
| | Consumption; speed | 7.77 kg/100 km; 82 km/h | Rated-range basis; scenario |
| Station | External hydrogen supply | 250 kg/day/station | Arup station design [5] and scenario settings (Table S3) |
| | Usable H35 buffer; initial level | 265 kg; 50% | |
| | Recovery; H35 bays; full refueling | 8.3 h; 1; 15 min | |
| Supply | Temporal hydrogen-availability shape | NESO WIND + WIND_EMB | Half-hourly series [24] |
| Driver | Driving/break; daily driving/rest | 4.5 h/45 min; 9 h/11 h | UK/EU rules [19] |

It also increases the number of minimum- and one-extra-stop paths and finally reduces the longest leg and spacing imbalance. The nested construction isolates the effect of infrastructure maturity because each expansion adds stations without removing earlier sites. All three layouts have a 232-km longest leg, require at least two refueling stops, and contain no mandatory intermediate station. Their feasible path counts rise from 21 at K5 to 225 at K8 and 960 at K10, creating progressively richer routing and coordination choices without changing the vehicle or station model.

### *C. Vehicle, Station, and Hydrogen-Supply Parameters*

Table I gives the parameters that applied in the main case. The vehicle model follows a 350-bar heavy-duty fuel-cell truck with 31.08 kg usable hydrogen [23]. The station design specifies a nominal supply of 250 kg/day and 265 kg of usable H35 buffer storage at 500 bar [5]. We modeled one H35 bay per station, initialized each buffer at 50%, and set the nominal full refueling time to 15 min. Refueling, inventory recovery, and driver-hour dynamics are simulated explicitly. Full parameter definitions and sensitivity values appear in Supplementary Table S3.

Half-hourly hydrogen availability is shaped using the sum of transmission-connected and embedded wind generation, $WIND + WIND_EMB$, from the NESO Historic GB Generation Mix dataset [24]. For each year, we divide each half-hourly wind value by its annual mean and multiply the resulting ratio by the nominal station supply rate. Daily hydrogen supply therefore varies with the wind profile.

### *D. Baselines and Fairness*

**1) Rule-based baseline:** Vehicles keep driving while the next movement is feasible and refuel or rest only when the corresponding need is reached. The policy uses no fleet coordination, future queue preview, or inventory scheduling, and represents direct driver-level operation.

**2) Optimization references:** MILP-L gives a lower bound on fleet completion time by adding the minimum driving, rest and refueling times with no competition for station resources. MILP-U uses the full supply profile to assign a route, refueling and rest plan to each truck. The assignment balances individual plan duration, the largest amount of hydrogen requested at any station and the peak number of plans needing service in the same station and time bin. We replay the assignment with all trucks sharing the stations. The time of the last arrival gives a feasible upper bound. Both serve as offline references. The Supplementary Material gives their objectives, constraints and solution procedures in (S3)–(S11) and reports results for each supply window in Table S4.

**3) Standard learning baselines:** PPO, IPPO, MAPPO, and HAPPO cover single-policy, independent-agent, centralized-training, and sequential multi-agent policy optimization. They share the same action bundles, feasibility masks, event environment, reward components and weights, encoder widths, training budget, and paired random seeds.

**4) Proposed method:** HIRM-HAPPO uses the same environment and reward components. At execution each truck observes the updated reservation counts. During training the two value heads learn from the team and vehicle coordination rewards. We evaluated the learning methods with five paired training seeds on the same frozen cases.

### *E. Metrics and Statistical Protocol*

**1) Fleet task completion rate:** the percentage of runs in which every vehicle reaches Glasgow within 72 h while satisfying the hydrogen, station-capacity, and driver-hours constraints in Section II.

**2) Fleet completion time:** the interval from the first fleet departure to the arrival of the final vehicle of the fleet. It measures how quickly the full transport task is delivered rather than how quickly an average vehicle finishes.

**3) P95 cumulative queueing time:** the 95th percentile across vehicles of total queueing accumulated over all refueling stops. The tail measure exposes concentrated delay that a fleet mean can conceal.

**4) Hydrogen refueling stops:** the mean number of en-route hydrogen-service visits per vehicle. It tests whether completion-time and queueing gains are achieved without adding operational stops.

We trained the learning methods on 2023 wind profiles. The three 2024 supply windows served for model selection and the ablation in Fig. 5. We evaluated the frozen policies on three held-out 2025 windows for the main comparison in Fig. 4. Both experiments used 30 trucks, ten stations, and the same five training seeds. For each learning method in these two figures, we averaged completion time, P95 queueing time, and refueling stops over completed runs within each seed, then reported the mean and standard deviation across seeds.

## V. RESULTS AND DISCUSSION

### *A. Performance Under Equal Infrastructure*

Across the three held-out 2025 supply windows, we compared all methods using a 30-vehicle fleet ($N = 30$) and ten available hydrogen stations ($K = 10$). Each station had one H35 service bay and a nominal hydrogen supply of 250 kg/day. As shown in Fig. 4, HIRM-HAPPO was the only learning-based method to complete all fleet tasks across the 15 seed-supply-window evaluations. The fleet task completion rates of PPO, IPPO, MAPPO, and HAPPO were 80.0%, 80.0%, 86.7%, and 86.7%, respectively.

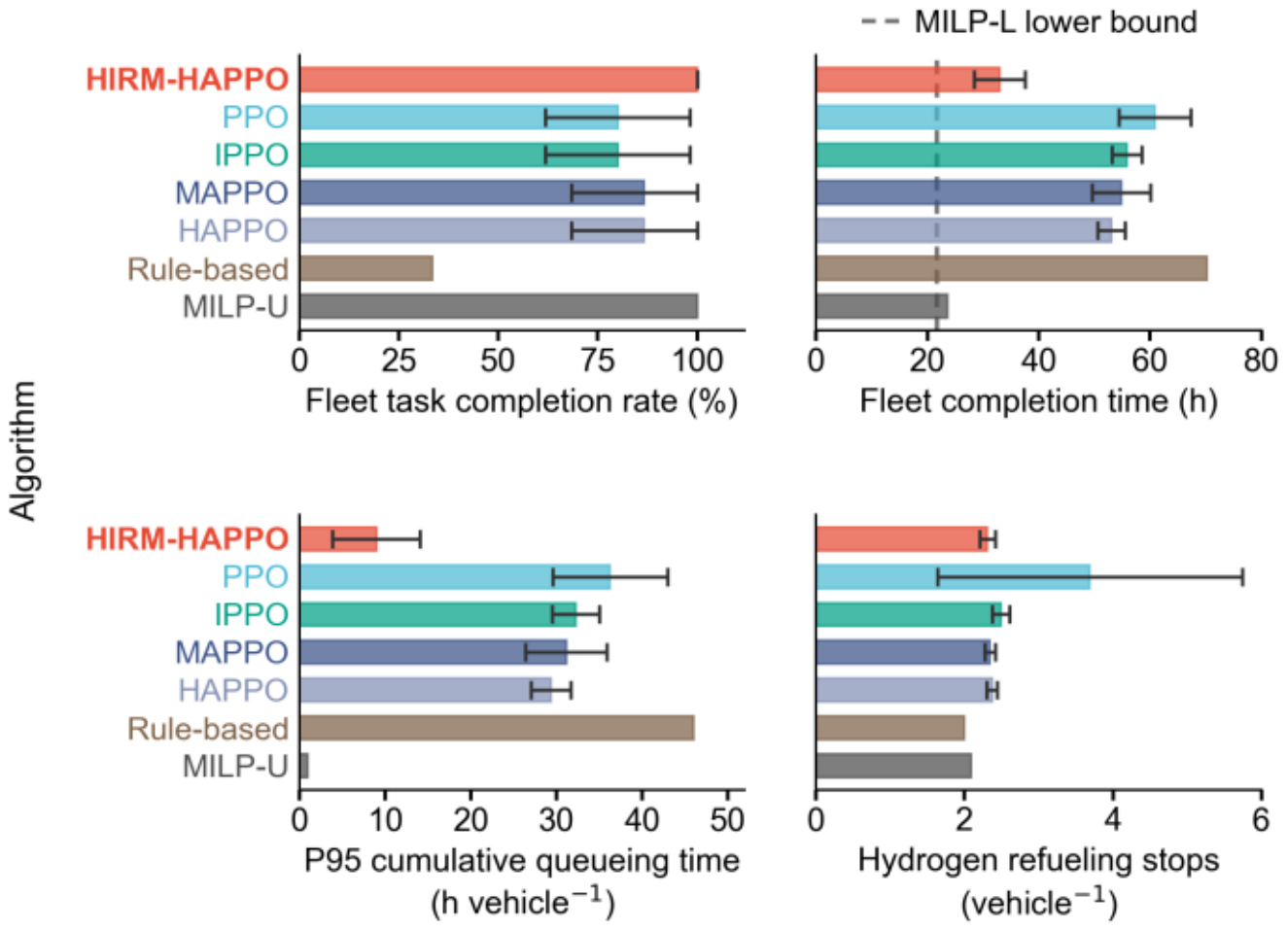

Fig. 4. Main algorithm comparison.

Among task-complete runs, HIRM-HAPPO achieved a fleet completion time of 33.00 h and a P95 cumulative queueing time of 8.96 h. Compared with HAPPO, the strongest learning-based baseline, these values were reduced by 37.8% and 69.5%, respectively. HIRM-HAPPO required an average of 2.31 hydrogen refueling stops per vehicle, comparable to the other successful methods. Its advantage therefore came from better refueling timing, station selection, and fleet coordination rather than additional refueling stops.

MILP-L and MILP-U achieved fleet completion times of 21.72 and 23.57 h, respectively, while MILP-U recorded a P95 cumulative queueing time of 0.97 h. HIRM-HAPPO finished 9.43 h after MILP-U, the smallest gap among the online controllers. By contrast, the uncoordinated rule-based baseline completed the fleet task in only one of the three supply windows (33.3%), taking 70.22 h compared with 32.79 h for HIRM-HAPPO in that same window.

### *B. Contribution of Reservation and Marginal Credit*

Across the three 2024 supply windows (Fig. 5), HAPPO completed 10 of 15 fleet tasks. Adding sequential reservation raised this to 11. In the additional low-initial-supply run, HAPPO brought 22 of 30 trucks to Glasgow. With reservation, all 30 arrived in 70.08 h.

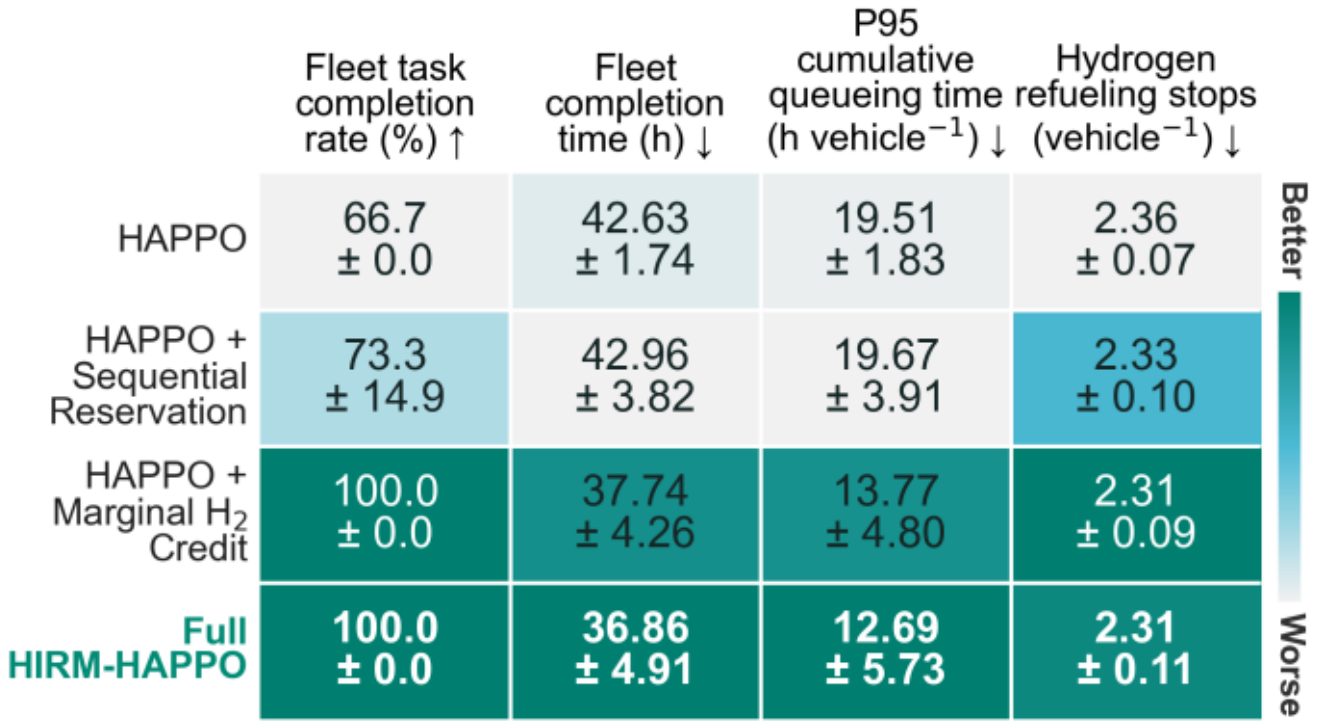

| | Fleet task completion rate (%) ↑ | Fleet completion time (h) ↓ | P95 cumulative queueing time (h $vehicle^{-1}$) ↓ | Hydrogen refueling stops ($vehicle^{-1}$) ↓ |
| --- | --- | --- | --- | --- |
| HAPPO | 66.7 ± 0.0 | 42.63 ± 1.74 | 19.51 ± 1.83 | 2.36 ± 0.07 |
| HAPPO + Sequential Reservation | 73.3 ± 14.9 | 42.96 ± 3.82 | 19.67 ± 3.91 | 2.33 ± 0.10 |
| HAPPO + Marginal $H_2$ Credit | 100.0 ± 0.0 | 37.74 ± 4.26 | 13.77 ± 4.80 | 2.31 ± 0.09 |
| **Full HIRM-HAPPO** | **100.0 ± 0.0** | **36.86 ± 4.91** | **12.69 ± 5.73** | **2.31 ± 0.11** |

Fig. 5. HIRM-HAPPO ablation.

Including that run raised the seed-averaged completion time for HAPPO with reservation to 42.96 h, compared with 42.63

h for HAPPO alone. Across the ten tasks completed by both methods, reservation shortened mean fleet completion time by 1.82 h and P95 cumulative queueing time by 1.98 h.

Marginal hydrogen credit produced the largest gain in completion, bringing all 30 trucks to Glasgow in all 15 runs. Adding sequential reservation to the credit variant reduced mean fleet completion time from 37.74 to 36.86 h and P95 cumulative queueing time from 13.77 to 12.69 h across the same 15 runs. Both variants averaged 2.31 refueling stops per truck.

## *C. Coordination as a Bridge During Infrastructure Deployment*

Fig. 6 compares the five frozen policies across three 2025 supply windows. We varied daily hydrogen supply with one H35 bay per station, then compared one and two bays at 250 kg/day. Colours identify algorithms and marker shapes identify station configurations. Filled markers indicate completion in every run and open markers indicate partial completion. For Figs. 6 and 7, we averaged times over completed runs within each seed and plotted the mean and standard deviation across seeds. Under the base configuration of 250 kg/day and one bay per station, HIRM-HAPPO completed every fleet task with a fleet completion time of 33.00 h and a P95 cumulative queueing time of 8.96 h. None of the four standard reinforcement-learning methods achieved full fleet completion under the same resources.

HAPPO reached 100% fleet completion when daily hydrogen supply increased to 500 kg per station. At 1000 kg/day, HAPPO first matched both time metrics of HIRM-HAPPO at 250 kg/day, with a fleet completion time of 31.66 h and a P95 cumulative queueing time of 8.65 h. The other learning-based baselines followed the same general pattern: additional hydrogen improved their performance, but much larger physical resources were required to compensate for uncoordinated decisions.

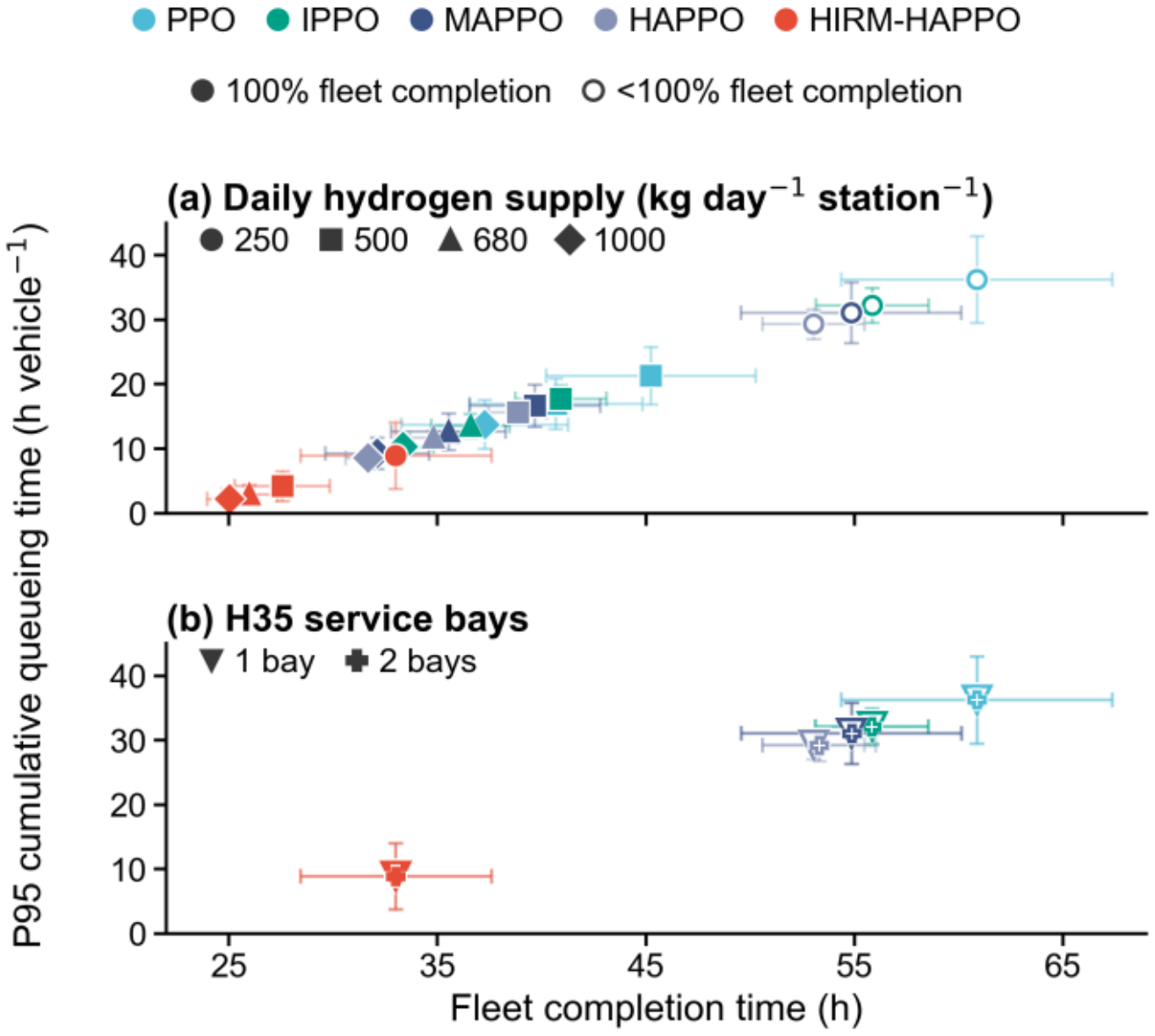

Fig. 6. Fleet performance by station capacity.

Adding a second H35 bay at the base supply level did not change the completion rates and produced little change in completion time or queueing time. The main constraint was therefore the timing and allocation of available hydrogen rather than dispenser concurrency. This result gives the control method a clear infrastructure role. During the early deployment of a hydrogen corridor, coordinated operation can support reliable fleet service before every station has reached its mature supply capacity.

## *D. Generalization Across Fleet Load and Hydrogen Supply*

Under the same 2025 supply conditions, Fig. 7 compares fleet sizes at ten active stations. For the 30-vehicle fleet, it also compares pilot, intermediate and expanded layouts with five, eight and ten stations, respectively. The single-vehicle case provides a reference for travel without fleet competition. HIRM-HAPPO maintained 100% task completion for every tested fleet size, from one to 30 vehicles (N = 1-30). The standard learning methods performed adequately at low fleet loads, but their completion rates declined as the number of vehicles increased. For the main 30-vehicle fleet, PPO and IPPO completed 80.0% of the fleet tasks, while MAPPO and HAPPO completed 86.7%. HIRM-HAPPO retained full completion and reduced fleet completion time and P95 cumulative queueing time by 37.8% and 69.5%, respectively, relative to HAPPO.

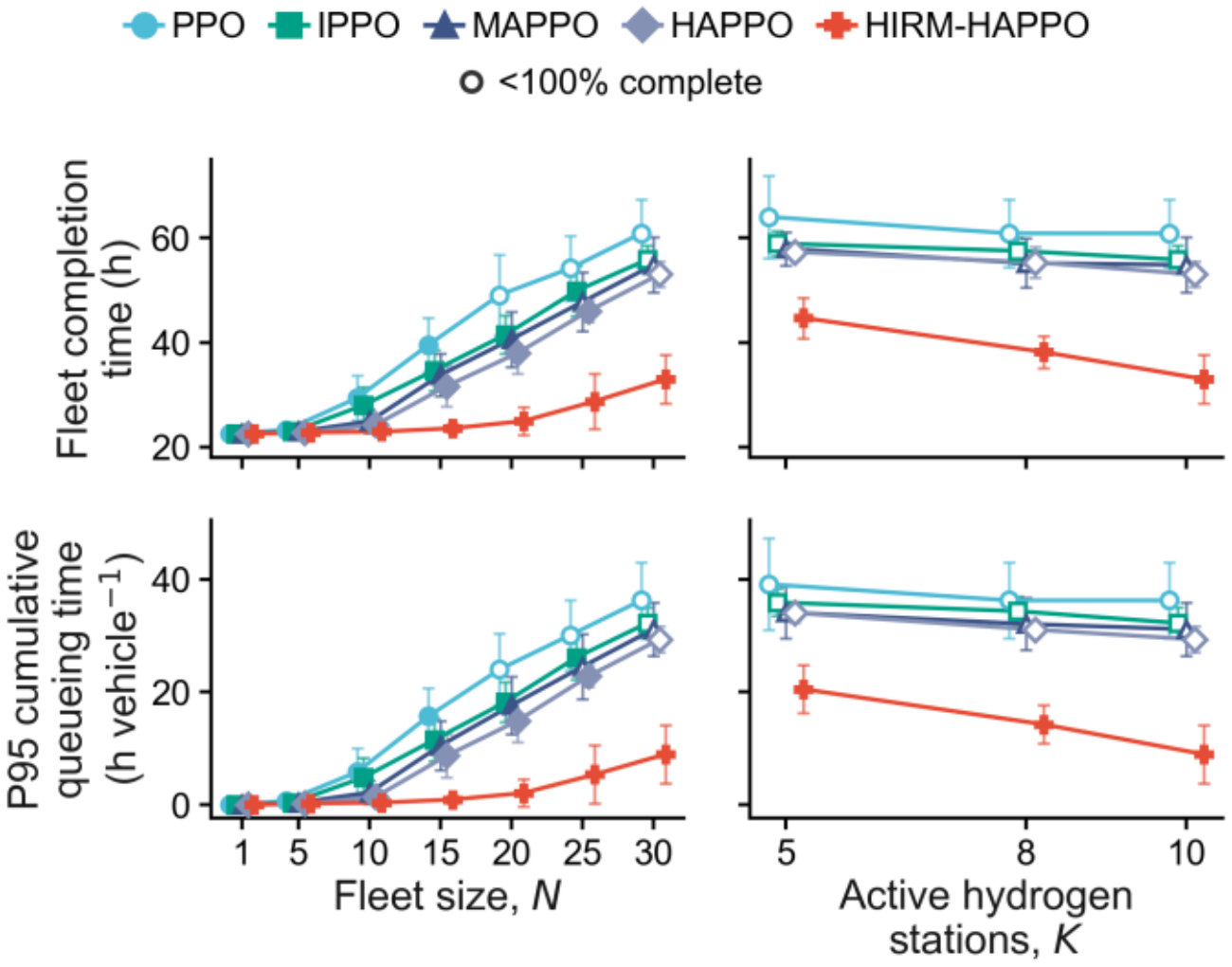

Fig. 7. Fleet size and station deployment.

The station-deployment experiment produced a consistent result. With five available hydrogen stations (K = 5), the completion rates of the standard learning methods ranged from 66.7% to 80.0%, whereas HIRM-HAPPO completed every fleet task. Expanding the network to ten available stations (K = 10) raised the baseline completion rates to 80.0%-86.7%, but did not eliminate failed fleet operations. For HIRM-HAPPO, the same expansion reduced fleet completion time from 44.71 to 33.00 h and P95 cumulative queueing time from 20.52 to 8.96 h. Infrastructure expansion therefore improved service efficiency after HIRM-HAPPO had already secured operational feasibility.

Fig. 8 compares three independent wind-profile years for the 30-vehicle fleet at ten stations. The rows show normal supply, low initial supply and high variability. For each year and condition, points and error bars give the mean and standard deviation across seeds that completed the task. Open markers denote partial completion. A cross marks zero completions, for which both time metrics are omitted. Across the resulting 45 evaluations, HIRM-HAPPO completed 45/45 fleet tasks. PPO, IPPO, MAPPO, and HAPPO completed 27/45, 27/45, 29/45, and 28/45 tasks, respectively.

Low initial supply created the strongest operational challenge. Under the 2023 and 2024 low-initial-supply profiles, none of the standard learning methods completed a fleet task, whereas HIRM-HAPPO completed all runs. Under the corresponding 2025 profile, the baselines completed the tasks but required 52.49-61.03 h, with P95 cumulative queueing times of 29.35-36.76 h. HIRM-HAPPO completed the fleet in 37.09 h with a P95 cumulative queueing time of 13.06 h.

All five learning methods completed every high-variability run. Across the three years, HIRM-HAPPO averaged 30.00 h for fleet completion and 6.14 h for P95 cumulative queueing time. The four baselines averaged 45.46–53.54 h and 22.30–29.46 h, respectively. These results show that low hydrogen availability at the beginning of an operation is more disruptive than supply variability alone. In both conditions, later trucks can adjust their station choices to the bookings already made.

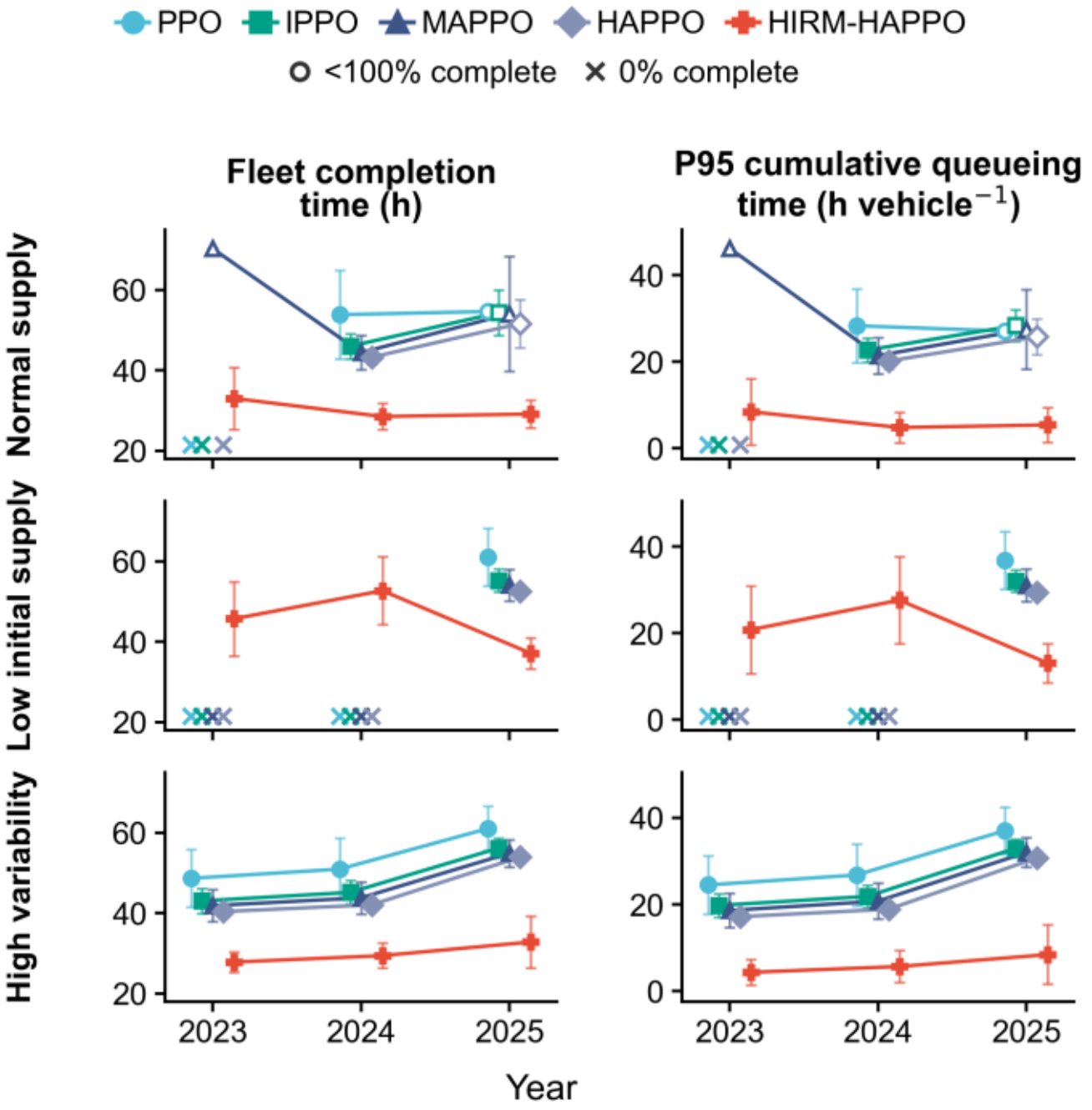

Fig. 8. Fleet performance by supply year and condition.

## *E. Online Feasibility and System Interpretation*

The HIRM-HAPPO joint-action procedure remained computationally lightweight for the main 30-vehicle fleet. Across the evaluated runs, the median P95 joint-decision latency was 2.35 ms, and the maximum was 2.46 ms. This processing time is negligible relative to the minute-scale refueling process and the hour-scale corridor journey. The sequential reservation procedure can therefore be executed whenever the fleet state changes without delaying vehicle operation.

The system-level results also show how coordination changes infrastructure use. Across 15 evaluations per layout, expanding from five to ten stations reduced the mean share of refueling stops handled by the busiest station from 30.7% to 18.3%. In seed 0 replays across the three supply windows, mean corridor throughput rose from 689.08 to 989.20 kg/day. HIRM-HAPPO used the additional route alternatives to distribute vehicle commitments across the corridor rather than moving the same queue to a larger number of stations.

Taken together, the experiments establish a consistent result. Physical infrastructure remains important, but infrastructure quantity alone does not determine fleet performance. HIRM-HAPPO combines action feasibility, sequential reservation, and vehicle-level marginal credit to make limited hydrogen resources usable by a complete fleet. This capability is most valuable during the early stages of corridor deployment, when hydrogen stations exist but their number, inventory, and service capacity have not yet reached mature-network levels.

# VI. CONCLUSION

Hydrogen refueling networks are built in stages, requiring long-haul freight services to operate reliably even when stations are sparse and hydrogen supplies are limited. Under these conditions, one truck’s refueling choice can leave a later arrival waiting for hydrogen even when a dispenser bay is free. To address this coupling, we developed a mass-conserving, event-driven corridor model that links vehicle hydrogen dynamics, statutory driver-hours limits, shared H35 bays, and time-varying station inventory recovery. Building on this model, HIRM-HAPPO propagates refueling bookings forward through sequential reservation during execution and assigns each truck marginal hydrogen credit for its impact on projected station pressure during training, supported by a dual-head critic. Across 15 evaluations on the 794-km Folkestone–Glasgow corridor with ten active stations, HIRM-HAPPO achieved 100% fleet task completion and reduced mean fleet completion time by 37.8% (to 33.00 h) and P95 cumulative queueing time by 69.5% (to 8.96 h) relative to HAPPO, the strongest learning baseline, without increasing refueling stops.

The phased deployment and supply-sensitivity experiments further quantify the infrastructure value of coordinated fleet control. HIRM-HAPPO maintained full fleet completion even at the five-station pilot stage, while expanding to ten stations shortened mean fleet completion time from 44.71 to 33.00 h. Moreover, at ten stations, standard HAPPO required four times the daily hydrogen supply per station (1,000 versus 250 kg $day^{-1}$) to match the completion time and queueing performance that HIRM-HAPPO achieved at 250 kg $day^{-1}$. Coordinating access to recoverable hydrogen thus serves as an operational bridge, enabling viable zero-emission freight services before corridor infrastructure reaches mature capacity.

To isolate the coupling between fleet refueling commitments and station inventory recovery, this study focuses on dedicated one-way corridor operations under exogenous hydrogen supply profiles. Building on this baseline, future work can extend the framework in two directions. First, incorporating stochastic travel times, mixed H35/H70 fleets, and uncoordinated background demand will evaluate reservation robustness under real-time operational disturbances. Second, coupling vehicle-side refueling coordination with active station-side electrolyzer scheduling, stationary storage, and power-grid services represents a natural next step toward integrated transport–energy corridor management.

## ACKNOWLEDGEMENTS

This work was supported in part by the Clean Energy and Equitable Transportation Solutions (CLEETS) NSF-UKRI Global Center under NSF Award No. 2330565 and UKRI Award No. EP/Y026233/1.